\documentclass{article}
\usepackage{color}
\usepackage{graphicx}
\usepackage{amsmath, amsthm}
\usepackage{mathtools}
\usepackage{natbib}
\usepackage{url}
\RequirePackage[colorlinks,citecolor=blue,urlcolor=blue]{hyperref}
\usepackage{xcolor}
\usepackage{chngcntr}
\usepackage{subfig}
\usepackage{hyperref}
\usepackage{algorithm}
\usepackage{algpseudocode}
\usepackage{setspace}
\newtheorem{theorem}{Theorem}

\usepackage{xfrac}
\definecolor{forest}{rgb}{0.133,0.545,0.133}
\usepackage{multirow}
\usepackage{amsfonts}

\usepackage{enumitem}
\usepackage{caption}
\usepackage{array}
\usepackage{makecell}

\evensidemargin=\oddsidemargin
\usepackage{etoolbox}

\newif\ifabbreviation
\pretocmd{\thebibliography}{\abbreviationfalse}{}{}
\AtBeginDocument{\abbreviationtrue}

\begin{document}
	\newcommand{\bb}{\boldsymbol{\beta}}

	\title{Efficient Sample Size Determination with Net Benefit}


	\author{Luke Hagar$^1$\footnote{Luke Hagar is the corresponding author and may be contacted at \url{luke.hagar@ubc.ca}.} \hspace{25pt} Mohsen Sadatsafavi$^2$ \hspace{25pt} Trevor J. Thomson$^2$ \hspace{25pt}
    Paul Gustafson$^1$ 
    \\ 
 $^1$\textit{Department of Statistics, The University of British Columbia} \\
 $^2$\textit{Faculty of Pharmaceutical Sciences, The University of British Columbia}}


	\date{}

	\maketitle

	\begin{abstract}

Many clinical and health economics studies assess the net health or monetary benefits of competing interventions based on decision-analytic modelling or data-driven approaches. The goal of such experiments is to inform decision makers about which intervention is optimal. Sample size determination methods determine optimal sample sizes that attain relevant design criteria, including those based on value of information analysis or obtaining a high probability of selecting the true optimal intervention. The standard practice is to conduct intensive Monte Carlo simulations that account for uncertainty in the optimal intervention at various sample sizes until a suitable one is found. In this paper, we propose a computationally efficient method to determine optimal sample sizes for studies with net benefit. Using new theoretical results that model expected net benefit as a function of the sample size, we assess design criteria throughout the sample-size space given simulations conducted at only two sample sizes. The broad applicability of our methodology is illustrated using three examples involving clinical risk prediction, Markov decision models, and nonparametric health economics analyses. 

		\bigskip

	\end{abstract}

	\maketitle

	\baselineskip=19.5pt



\section{Introduction}\label{sec:intro}

Decision makers are routinely tasked with choosing between  multiple available interventions or strategies in clinical and policy settings. Ideally, policy decisions between these competing interventions should be made by comparing their benefits and costs (benefits and harms may instead be considered in clinical settings). The population-level net benefit (NB) of an intervention formally quantifies its health or monetary benefits after accounting for its financial or societal costs \citep{schlaifer1961applied, briggs2006decision}. Selecting the intervention with the highest expected NB (ENB) provides a principled approach to decision making when information about expected benefits and costs are based on expert opinion or empirical data.

Before collecting empirical data, sample size determination (SSD) must be conducted for clinical and policy studies to ensure enough information is collected about intervention benefits and costs to reliably inform decision making and/or justify the budget of the study. SSD for studies with NB differs substantially from traditional SSD methods that aim to control (i) the type I and II error rates of a hypothesis test or (ii) the width of a confidence or credible interval for some estimand of interest \citep{willan2005value}. Traditional SSD methods account for sampling variability in the future data, but they may not accommodate uncertainty in the data-generating process at the design stage \citep{gubbiotti2011bayesian}. 

When designing empirical studies that base SSD on NB, uncertainty in the data-generating process (and thus uncertainty in the optimal intervention) is inherently incorporated  \citep{schlaifer1961applied}. This uncertainty is commonly incorporated by specifying a Bayesian prior distribution on various parameters of the data-generating process. The standard approach to SSD in this setting leverages intensive Monte Carlo simulations \citep{wang2002simulation}. First, many values for the data-generating parameters are simulated from the prior distribution. A sample of size $n$ is then simulated for each set of parameter values. Based on each sample, ENB for each intervention is obtained, requiring further computation. The obtained ENB values comprise an estimate for the joint sampling distribution of ENB across interventions with respect to the selected data-generating process and prior distribution.

Given an estimate of this sampling distribution, one can assess various quantities related to NB. Several such quantities are incorporated into the value of information framework. This framework is based on the expected value of sample information (EVSI): the expected gain in NB from collecting a sample of size $n$  \citep{willan2005value, briggs2006decision, jackson2022value}. Alternatively, optimality assurance is the probability of correctly identifying the intervention with the highest population-level NB based on ENB corresponding to a sample of size $n$ \citep{sadatsafavi2026bayesian}.  SSD often aims to select the $n$ that optimizes some quantity related to EVSI or the minimum $n$ such that optimality assurance exceeds some target value. The $n$-space is often explored using a grid search or bisection method until a suitable sample size is found \citep{wang2002simulation}, thereby requiring that the computationally intensive process to estimate the sampling distribution of ENB is repeated at many sample sizes.

Several recent contributions have focused on expediting ENB estimation for a given sample size $n$. For example, methods have been proposed to efficiently approximate the relationship between ENB and the sample data using regression \citep{strong2014estimating, strong2015estimating}, Gaussian approximations \citep{jalal2018gaussian, li2024accurate}, and importance sampling  \citep{menzies2016efficient}. Readers are directed to a review by \citet{kunst2020computing} and the references therein for further information. These strategies can expedite SSD by making it easier to estimate ENB (and its sampling distribution) at each value of $n$ considered. Nevertheless, substantial overhead may be required to implement such methods (e.g., identifying a suitable class of regression models, calculating effective prior sample sizes, or taking derivatives for Taylor series approximations).  

In this paper, we explore a complementary strategy to improve the computational efficiency of SSD for studies with NB. We propose a method to estimate the joint sampling distribution of ENB across interventions throughout the $n$-space using estimates of the sampling distribution at only two sample sizes. This approach is predicated on new theoretical results that we derive in this paper; its straightforward implementation promotes a computationally efficient and widely applicable approach to SSD with NB. To streamline our paper, we emphasize SSD where sampling distributions of ENB are estimated directly. We later discuss how our proposed method could be combined with the efficient methods to approximate ENB at a given sample size described in the previous paragraph.  

The remainder of this article is structured as follows. In Section \ref{sec:prelim}, we introduce background information to define NB, ENB, and the design criteria we use for SSD. In Section \ref{sec:proxy}, we construct a theoretical proxy to the joint sampling distribution of ENB across interventions. We then propose a method in Section \ref{sec:ssd} that adapts this theory to determine the optimal sample size $n$ that satisfies criteria related to optimality assurance or EVSI. This procedure requires simulations at only two sample sizes. In Section \ref{sec:ex}, we illustrate the use of our SSD framework with three varied examples based on clinical risk prediction, Markov decision models, and nonparametric health economics analyses. Section \ref{sec:disc} concludes with a discussion of extensions to this work.

\section{Preliminaries}\label{sec:prelim}

\subsection{Definitions}\label{sec:prelim.1}

We consider SSD for clinical or policy studies that provide decision makers with information about the net monetary or health benefits of $K$ competing interventions. We let $\boldsymbol{\theta}$ denote the vector of parameters used to calculate the population-level NB of each intervention. The population-level NB for intervention $k$ is defined as $\text{NB}_k(\boldsymbol{\theta})$, $k = 1, \dots, K$. $\text{NB}_k(\boldsymbol{\theta})$ may be obtained using various approaches, including simpler methods where NB is an explicit function of $\boldsymbol{\theta}$ or more complex ones where NB is derived from a health economic decision model with parameters $\boldsymbol{\theta}$. We elaborate on the types of NB calculations our methodology can accommodate when developing theory in Section \ref{sec:proxy}. 

The knowledge about the parameters that is available before conducting the study is summarized
through a prior distribution $p(\boldsymbol{\theta})$. This prior distribution induces uncertainty in $\{\text{NB}_k(\boldsymbol{\theta})\}_{k=1}^K$. Based on the prior information, the optimal intervention before collecting data is $\arg\max_{k} \mathbb{E}_{\boldsymbol{\theta}}[\text{NB}_k(\boldsymbol{\theta})]$. Our knowledge of NB and the optimal intervention will be updated using the planned study data. We broadly define $\mathcal{D}_n$ as a sample of size $n$ that will be collected during the study. Depending on the study, each observation in  $\mathcal{D}_n$ may consist of a scalar or multivariate response; additional explanatory covariates may also be incorporated into  $\mathcal{D}_n$ if needed. 

To prompt general notation, we let $\{\text{ENB}_k(\mathcal{D}_n)\}_{k=1}^K$ denote the ENB values across all interventions that have been obtained using the information from $\mathcal{D}_n$. For certain clinical and policy analyses, knowledge about NB is updated using the posterior distribution of $\boldsymbol{\theta}~|~\mathcal{D}_n$ obtained with a parametric model in a Bayesian framework. 
In that case, $\text{ENB}_k(\mathcal{D}_n) = \mathbb{E}_{\boldsymbol{\theta}}[\text{NB}_k(\boldsymbol{\theta})~|~\mathcal{D}_n]$. However, $\text{ENB}_k(\mathcal{D}_n)$ could instead be obtained using other methods, including frequentist approaches based on an estimator $\hat{\boldsymbol{\theta}}$ or nonparametric, data-driven approaches \citep{sadatsafavi2026bayesian}. Our notation for ENB is thus agnostic to how $\mathcal{D}_n$ may or may not inform plausible values of $\boldsymbol{\theta}$. We provide further detail about how $\text{ENB}_k(\mathcal{D}_n)$ is obtained for each of our examples in Section \ref{sec:ex}.

The first design criterion we consider for SSD is based on optimality assurance. Optimality assurance is the probability that we will correctly identify which intervention has the highest population-level NB based on $\mathcal{D}_n$. After the data are collected, the optimal intervention is declared as 
\begin{equation*}
    W(\mathcal{D}_n) = \arg\max_k \text{ENB}_k(\mathcal{D}_n).
\end{equation*}
Optimality assurance for a study of size $n$ is the probability that the population-level NB
of this intervention is the maximum possible NB:
\begin{align}\label{eq:oa}
OA(n) = \Pr\big[\text{NB}_{W(\mathcal{D}_n)}(\boldsymbol{\theta}) = \max_k\{\text{NB}_k(\boldsymbol{\theta})\}\big].
\end{align}
Given standard consistency assumptions for the relevant estimator or posterior distribution of $\boldsymbol{\theta}$ \citep{vaart1998bvm}, optimality assurance increases to 1 as $n$ increases. Our first criterion for SSD with NB selects the minimum sample size $n$ such that $OA(n) \ge \Gamma$, where $\Gamma \in (0,1)$ is some target value. Commonly, $\Gamma$ is a large probability like 0.8 or 0.9. 

We also consider SSD criteria based on EVSI. While our methods accommodate various EVSI criteria, we emphasize relative EVSI in this paper. This focus on relative EVSI allows us to define the optimal sample size using minimization criteria, prompting consistency with optimality assurance. Throughout the paper, we describe and illustrate how our method can accommodate other EVSI criteria, including the ENB of sampling (ENBS) that compares the EVSI to costs incurred by conducting the study \citep{vervaart2024calculating}. 

To define relative EVSI, we must first define the expected value of sample information and the expected value of perfect information (EVPI). The EVSI is defined as the expected improvement in population-level NB from conducting a study of size $n$ with respect to the NB of the optimal intervention based on prior information:
\begin{align}\label{eq:evsi}
EVSI(n) = \mathbb{E}_{\boldsymbol{\theta}}\big[\mathbb{E}_{\mathcal{D}_n|\boldsymbol{\theta}}\big(\text{NB}_{W(\mathcal{D}_n)}(\boldsymbol{\theta})\big)\big] - \max_{k} \mathbb{E}_{\boldsymbol{\theta}}\big[\text{NB}_k(\boldsymbol{\theta})\big].
\end{align}
The first term of the difference in (\ref{eq:evsi}) is the expected population-level NB of the intervention that will be declared optimal based on $\mathcal{D}_n$; the second term is the expected population-level NB of the best intervention under prior information. 

The EVSI is a non-decreasing function of $n$. Its maximum value occurs when the sample size is $\infty$ (i.e., we can definitively determine the optimal intervention when we have access to the entire population of interest). The expected improvement in NB from this perfect information is the EVPI \citep{sadatsafavi2022uncertainty, sadatsafavi2025expected}, and this quantity can be calculated as 
\begin{align}\label{eq:evpi}
EVPI = \mathbb{E}_{\boldsymbol{\theta}}\big[\max_{k} \text{NB}_k(\boldsymbol{\theta})\big] - \max_{k} \mathbb{E}_{\boldsymbol{\theta}}\big[\text{NB}_k(\boldsymbol{\theta})\big].
\end{align}
Both EVSI and EVPI are expressed in the same units as NB. Because these units are context specific, we emphasize the use of a unit-less quantity to implement SSD. In particular, we focus on the relative EVSI as the ratio of EVSI and EVPI \citep{sadatsafavi2026bayesian}. 

This value can be computed as $rEVSI(n) = EVSI(n)/EVPI$, and it has an intuitive interpretation. For instance, an $rEVSI(n)$ value of 0.8 implies that a study of size $n$ is expected to reduce the expected population-level NB loss due to prior uncertainty by 80\%.  Like optimality assurance, relative EVSI increases to 1 as $n$ increases under standard consistency assumptions. Our second criterion for SSD with NB selects the minimum sample size $n$ such that $rEVSI(n) \ge \Gamma$, for some target value $\Gamma$. In this paper, we emphasize the case where \emph{either} optimality assurance or relative EVSI is used to guide SSD. If desired, it is straightforward to extend SSD to take the maximum of the two sample sizes recommended from each SSD criterion, where each criterion may be defined using different values for $\Gamma$.

\subsection{Computational Bottleneck}

Algorithm \ref{alg.int} details a standard procedure based on Monte Carlo simulation to compute optimality assurance or relative EVSI for a given sample size $n$ using an estimate of the sampling distribution of ENB. Before explaining why SSD methods that repeatedly implement Algorithm \ref{alg.int} are computationally intensive, we introduce several inputs for this algorithm that were not discussed in Section \ref{sec:prelim.1}. First, $R$ is the number of simulation repetitions per sample size considered. The number of repetitions $R$ is typically very large to adequately characterize the variability in $p(\boldsymbol{\theta})$ and the data $\mathcal{D}_n$; $R = 10^4$ and $R = 10^5$ are common choices \citep{li2024accurate, sadatsafavi2026bayesian}. We focus on settings where the criterion for the algorithm is selected as optimality assurance ($OA$) or relative EVSI. 

\begin{algorithm}
\caption{Estimation of NB Quantities with Sampling Distributions}
\label{alg.int}

\begin{algorithmic}[1]
\setstretch{1.2}
\Procedure{Estimate}{$n$, $K$, $p(\boldsymbol{\theta})$, $R$, criterion}
\For{$r$ in 1:$R$}
    \State Generate $\boldsymbol{\theta}_{r} \sim p(\boldsymbol{\theta})$ and compute $\{\text{NB}_k(\boldsymbol{\theta}_r)\}_{k=1}^K$
    \State $m_r \leftarrow \max_k \text{NB}_k(\boldsymbol{\theta}_r)$
    \State Generate $\mathcal{D}_{n, r}$ using a process parameterized by $\boldsymbol{\theta}_r$
    \State Obtain $\{\text{ENB}_k(\mathcal{D}_{n, r})\}_{k = 1}^K$ using desired method
    \State $W(\mathcal{D}_{n, r}) \leftarrow \max_k \text{ENB}_k(\mathcal{D}_{n, r})$
    \State $\widehat{m}_r \leftarrow \text{NB}_{W(\mathcal{D}_{n, r})}(\boldsymbol{\theta}_r)$
    \EndFor
    \If {criterion is $OA$}
    \State \Return $R^{-1}\sum_{r=1}^R \mathbb{I}\{\widehat{m}_r = m_r\}$
    \Else
            \State $m^* \leftarrow \max_k R^{-1}\sum_{r=1}^R\text{NB}_k(\boldsymbol{\theta}_r)$
    \State \Return $\dfrac{R^{-1}\sum_{r=1}^R\widehat{m}_r - m^*}{R^{-1}\sum_{r=1}^Rm_r - m^*}$

    \EndIf
\EndProcedure

\end{algorithmic}
\end{algorithm}

Lines 3 and 4 of Algorithm \ref{alg.int} generate parameter values $\boldsymbol{\theta}_r$ in simulation repetition $r$, along with a corresponding set of population-level $\{\text{NB}_k(\boldsymbol{\theta}_r)\}_{k=1}^K$. This set $\{\boldsymbol{\theta}_r\}_{r=1}^R$ and the corresponding NB values are often called the probabilistic analysis data set. We denote the highest population-level NB in simulation repetition $r$  as $m_r$. Given $\boldsymbol{\theta}_r$, a sample $\mathcal{D}_{n,r}$ can be generated in Line 5, and we can obtain the ENB for all interventions based on this sample in Line 6. The descriptions in Lines 5 and 6 are intentionally kept at a high level to apply broadly to many studies; specific details for our examples will be provided in Section \ref{sec:ex}.  

In Lines 7 and 8 of Algorithm \ref{alg.int}, we index the intervention with the highest ENB in simulation repetition $r$ as $W(\mathcal{D}_{n, r})$, and we extract the corresponding population-level NB as $\widehat{m}_r$. These quantities are used to compute optimality assurance in Line 11 or relative EVSI in Line 14. Relative EVSI also requires that we estimate the expected population-level NB of the best intervention under prior information (i.e., $m^*$ in Line 13). We note that the collection of $\{\{\text{ENB}_k(\mathcal{D}_{n,r})\}_{k=1}^K\}_{r=1}^R$ values from Line 6 of Algorithm \ref{alg.int} estimates the joint sampling distribution of ENB across interventions. For a given implementation of Algorithm \ref{alg.int}, we determine that a sample size $n$ is sufficiently large if the optimality assurance or relative EVSI based on this estimated sampling distribution is at least equal to the target value $\Gamma$. We aim to find the minimum sample size $n$ such that the relevant SSD criterion is satisfied. To estimate other criteria based on EVSI, one would simply return a different function of $R^{-1}\sum_{r=1}^R\widehat{m}_r - m^*$ than that in Line 14. An example is provided in Section \ref{sec:ex}. 

 While the $\{\boldsymbol{\theta}\}_{r=1}^R$ and $\{m_r\}_{r=1}^R$ values may be reused from previous implementations (i.e., an offline implementation), the remainder of the procedure in Algorithm \ref{alg.int} requires reimplementation for each $n$ value we consider. This process is often computationally intensive -- particularly the computation in Lines 5 and 6. However, we can reduce the computational burden by repurposing the results from Algorithm \ref{alg.int} for previously considered sample sizes to estimate optimality assurance or EVSI-related quantities for new $n$ values. This process would allow us to explore new $n$ values without conducting additional simulations. We begin the development of such a method for the design of studies with NB in Section \ref{sec:proxy}.

\section{A Proxy for the Sampling Distribution of Expected Net Benefit}\label{sec:proxy}

To motivate our SSD approach proposed in Section \ref{sec:ssd}, we develop a proxy to the joint sampling distribution of ENB across interventions. While these proxies underpin the theory that substantiates our methodology, our methods do not directly use them. We instead estimate the true joint sampling distribution of ENB by generating data $\mathcal{D}_n$ using the procedure in Algorithm \ref{alg.int}. Related work has explored computationally efficient experimental design based on proxy sampling distributions of posterior probabilities \citep{hagar2025economical, hagar2026design, hagar2026fdr, hagar2026group}, but those methods aimed to control type I and II error rates in a hypothesis testing framework. New theoretical development is required to efficiently design studies with NB.  

The development and the use of our SSD method requires one condition on the joint sampling distribution of ENB. To describe this condition, we introduce vector notation for the population-level and expected NB across interventions such that ${\mathbf{NB}}(\boldsymbol{\theta}_r) = \{\text{NB}_k(\boldsymbol{\theta}_r)\}_{k=1}^K$ and ${\mathbf{ENB}}(\mathcal{D}_n) = \{\text{ENB}_k(\mathcal{D}_n)\}_{k=1}^K$. We note that ${\mathbf{ENB}}(\mathcal{D}_n)$ is a random quantity due to the sampling variability in $\mathcal{D}_n$. Our methodology relies on the following large-sample approximation to the sampling distribution of NB:
  \begin{equation}\label{eq:samp}
  {\mathbf{ENB}}(\mathcal{D}_n)~|~ \boldsymbol{\theta}_r \stackrel{\cdot}{\sim} \mathcal{N}\left({\mathbf{NB}}(\boldsymbol{\theta}_r), \dfrac{1}{n}\boldsymbol{\Lambda}_r\right),
\end{equation}
where $\boldsymbol{\Lambda}_r$ is an unscaled covariance matrix corresponding to $\boldsymbol{\theta}_r$ that is not a function of the sample size $n$. For various studies, $\boldsymbol{\Lambda}_r$ may be a function of the Fisher information of a likelihood function used to analyze the data $\mathcal{D}_n$. Nevertheless, we use general notation in (\ref{eq:samp}) to accommodate certain types of semiparametric and nonparametric analyses as described in Section \ref{sec:ex}. 

Practically speaking, the result in (\ref{eq:samp}) supposes that for a large enough sample $\mathcal{D}_n$ and fixed parameter values $\boldsymbol{\theta}_r$, the sampling distribution of ${\mathbf{ENB}}(\mathcal{D}_n)$ is approximately normal and centred around the population-level NB. The result in (\ref{eq:samp}) should generally hold true when ENB is obtained using  (i) maximum likelihood estimates under standard regularity conditions \citep{vaart1998bvm}, (ii) posterior means under the conditions for the Bernstein-von Mises theorem \citep{vaart1998bvm}, or (iii) a function of sample averages. However, the result in (\ref{eq:samp}) does not hold true in all settings. For instance, ENB could be computed using a decision tree such that the output is not a smooth function of $\mathcal{D}_n$. 

If practitioners are not sure whether the result in  (\ref{eq:samp}) holds true for their setting, the suitability of this approximation could be verified using small-scale simulations with several values of $n$ and $\boldsymbol{\theta}_r$. We describe why this result holds true for all examples we consider in Section \ref{sec:ex}. The result in (\ref{eq:samp}) concerns the joint sampling distribution of ENB  to accommodate an arbitrary dependence structure between its components. For distinct $h \ne k$, $\text{ENB}_h(\mathcal{D}_n)$ and $\text{ENB}_k(\mathcal{D}_n)$ are not independent when $\text{NB}_h(\boldsymbol{\theta}_r)$ and $\text{NB}_k(\boldsymbol{\theta}_r)$ are functions of the \emph{same} components in $\boldsymbol{\theta}_r$. In some studies, interventions $k = 1, \dots, K$ may be compared to a standard of care $(k = 0)$ for which the population-level NB is assumed to be known exactly based on past evidence. Our methodology can still be applied by setting $\text{NB}_0(\mathcal{D}_n)$ to this known constant in all simulation repetitions; the components of ${\mathbf{ENB}}(\mathcal{D}_n)$ are then also compared to $\text{NB}_0(\mathcal{D}_n)$ when computing optimality assurance and EVSI-related quantities. The result in (\ref{eq:samp}) thus need not apply to this well-established standard of care.

To develop our proxy used for theoretical purposes, a single realization from this $K$-dimensional multivariate normal distribution in (\ref{eq:samp}) could be generated using conditional cumulative distribution function (CDF) inversion and a point $\boldsymbol{u} = \{u_k \}_{k=1}^K \in [0,1]^K$. We obtain the first component of our proxy, $\text{ENB}_1(\boldsymbol{u}_r)$, as the $u_{1}$-quantile of the sampling distribution of $\text{ENB}_1(\mathcal{D}_{n}) ~|~ \boldsymbol{\theta}_{r}$. For the remaining components, we iteratively generate $\text{ENB}_k(\boldsymbol{u}_r)$ as the $u_{k}$-quantile of the sampling distribution of $\text{ENB}_k(\mathcal{D}_{n}) ~|~ \{\text{ENB}_h(\mathcal{D}_{n}) = \text{ENB}_h(\boldsymbol{u}_r)\}_{h=1}^{k-1}, \hspace*{0.1pt} \boldsymbol{\theta}_{r}$. While our simplified notation for $\textbf{ENB}(\boldsymbol{u}_r)$ emphasizes the dependence on $\boldsymbol{u}_r$, we note that each $\text{ENB}_k(\boldsymbol{u}_r)$ value also depends on $n$ and $\boldsymbol{\theta}_r$ through the distribution in (\ref{eq:samp}). A collection of the resulting $\{\text{ENB}_k(\boldsymbol{u}_r)\}_{k=1}^K$ values obtained using a set of $R$ points $\{\boldsymbol{u}_{r}\}_{r = 1}^m \sim \mathcal{U}\left([0,1]^{K}\right)$ and parameter values $\boldsymbol{\theta}_r \sim p(\boldsymbol{\theta})$ defines our proxy to the joint sampling distribution of ENB. Because this proxy sampling distribution is based on large-sample results, the proxy and true sampling distributions could differ materially for finite $n$. 

Therefore, the proxy sampling distribution only motivates our theoretical result in Theorem \ref{thm1}. This result ensures that in the large-sample proxy, the logarithm of the absolute difference between $\text{ENB}_k(\boldsymbol{u}_r)~|$ $\{\text{ENB}_h(\boldsymbol{u}_r)\}_{h=1}^{k-1}$ and $\text{NB}_k(\boldsymbol{\theta}_r)$ is a linear function of $\log(n)$ for each intervention $k$.  For $k = 1$, the conditioning set $\{\text{ENB}_h(\boldsymbol{u}_r)\}_{h=1}^{k-1}$ is empty.  To distinguish between notation for conditioning and absolute values, we use $\lVert \cdot \rVert$ to denote the absolute value of a scalar quantity. We later adapt this result to assess optimality assurance and EVSI-related quantities across a wide range of sample sizes by estimating the true joint sampling distribution of ENB at only \emph{two} values of $n$. 

There are two sources of randomness in the proxy sampling distribution of $\textbf{ENB}(\boldsymbol{u}_r)$. The first is associated with $\boldsymbol{\theta}_r$. The second source is related to the point $\boldsymbol{u}_r$ that serves as a conduit for the data $\mathcal{D}_{n,r}$ used to estimate ENB. When conditioning on $\boldsymbol{\theta}_r$ and $\boldsymbol{u}_r$, $\text{ENB}_k(\boldsymbol{u}_r)~|~\{\text{ENB}_h(\boldsymbol{u}_r)\}_{h=1}^{k-1}$ is a deterministic function of $n$ corresponding to the (conditional) quantiles of the proxy sampling distribution. In Theorem \ref{thm1}, we  examine the deterministic behaviour of $\text{ENB}_k(\boldsymbol{u}_r)~|~\{\text{ENB}_h(\boldsymbol{u}_r)\}_{h=1}^{k-1}$ as the sample size changes.

\begin{theorem}\label{thm1}
    For any $\boldsymbol{\theta}_{r}$ such that $p(\boldsymbol{\theta}) > 0$, let the joint sampling distribution of ENB admit the large-sample approximation in (\ref{eq:samp}).
    We consider a given point $\boldsymbol{u}_{r} = \{u_{r,k}\}_{k=1}^K \in [0,1]^{K}$. For $k = 1, \dots, K$, the functions $\emph{ENB}_k(\boldsymbol{u}_r)$ from the proxy sampling distribution are such that
    \vspace*{-2pt}
 \begin{enumerate}
     \item[(a)] $\emph{ENB}_k(\boldsymbol{u}_r)~|~\{\emph{ENB}_h(\boldsymbol{u}_r)\}_{h=1}^{k-1} = \emph{NB}_k(\boldsymbol{\theta}_r) +\frac{1}{\sqrt{n}}\times \omega_k\left(\{u_{r,h}\}_{h=1}^k, \boldsymbol{\theta}_r\right)$, where $\omega_k(\cdot)$ is a not a function of $n$ as defined in Appendix A.
     \item[(b)] $\emph{log}\left(\left\lVert\emph{ENB}_k(\boldsymbol{u}_r)~|~\{\emph{ENB}_h(\boldsymbol{u}_r)\}_{h=1}^{k-1} -  \emph{NB}_k(\boldsymbol{\theta}_r)\right\rVert\right)$ is a linear function of $\log(n)$ with slope $-0.5$ and intercept $\log\left(\left\lVert\omega\left(\{u_{r,h}\}_{h=1}^k, \boldsymbol{\theta}_r\right)\right\rVert\right)$.
 \end{enumerate}
\end{theorem} 

We prove Theorem \ref{thm1} in Appendix A of the supplement; part $(b)$ follows directly from part $(a)$.  We now consider the practical implications of Theorem \ref{thm1}. The slope in part $(b)$ is a constant that does not depend on $n$, $\boldsymbol{\theta}_r$, or the point $\boldsymbol{u}_r$, which controls the dependence in the joint proxy sampling distribution. By simply reordering the interventions, we thus observe that the slopes of $\log\left(\left\lVert\text{ENB}_k(\boldsymbol{u}_r)~|~\{\text{ENB}_h(\boldsymbol{u}_r)\}_{h=1}^{k-1} -  \text{NB}_k(\boldsymbol{\theta}_r)\right\rVert\right)$ and $\log\left(\left\lVert\text{ENB}_k(\boldsymbol{u}_r) -  \text{NB}_k(\boldsymbol{\theta}_r)\right\rVert\right)$ are the same. Those linear functions of $\log(n)$ can be used to model the proxy sampling distribution of ENB globally throughout the $n$-space when the sample size is large enough to ensure the approximation in (\ref{eq:samp}) is reasonable. This modelling approach based on linear approximations should be locally suitable for a range of smaller sample sizes.  

 In Section \ref{sec:ssd}, we exploit and adapt these linear trends in the proxy sampling distribution to flexibly model $\textbf{ENB}(\mathcal{D}_{n,r})$ using linear functions of $\log(n)$ when simulating samples $\mathcal{D}_{n, r}$ as in Algorithm \ref{alg.int}. To ensure our method performs well with finite sample sizes, we allow the slopes and intercepts from part $(b)$ of Theorem \ref{thm1} to differ from their asymptotic values based on (\ref{eq:samp}); the slopes and intercepts are instead calibrated using simulation results from two sample sizes. The good performance of our simulation-based method is illustrated in Section \ref{sec:ex}.

\section{Efficient Sample Size Determination}\label{sec:ssd}

   We now generalize the results from Theorem \ref{thm1} to develop the procedure in
   Algorithm \ref{alg2}. This procedure allows users to efficiently explore the $n$-space to find the optimal sample size according to their SSD criterion. Algorithm \ref{alg2} is efficient because we estimate the true joint sampling distribution of ENB via simulation at only two sample sizes: $n_0$ and $n_1$. The initial sample size $n_0$ is an input for Algorithm \ref{alg2}, and it can be selected based on the anticipated budget for the study. We elaborate on several steps of Algorithm \ref{alg2} below.

\begin{algorithm}
\caption{Procedure to Determine Optimal Sample Size}
\label{alg2}

\begin{algorithmic}[1]
\setstretch{1.25}
\Procedure{SSD}{$K$, $p(\boldsymbol{\theta})$, $R$, $\Gamma$, criterion, $n_0$}
\State Generate $\{\boldsymbol{\theta}_r\}_{r=1}^R \sim p(\boldsymbol{\theta})$ to consider all $n$
\State Obtain $\{\textbf{NB}(\boldsymbol{\theta}_r)\}_{r=1}^R$, $\{m_r\}_{r=1}^R$, and $m^*$ as in Algorithm \ref{alg.int} for all $n$
\State Extract $\{\{\text{ENB}_k(\mathcal{D}_{n_0, r})\}_{k=1}^K\}_{r=1}^R$ from Algorithm \ref{alg.int}
\For{$r$ in $1$:$R$}
\For{$k$ in $1$:$K$}
\State Use the linear function of $\log(n)$ passing through $(\log(n_0), \log(\lVert \text{ENB}_k(\mathcal{D}_{n_0, r}) - \text{NB}_k(\boldsymbol{\theta}_r) \rVert))$ \linebreak \hspace*{42pt} with slope -0.5 to get $\log(\lVert \text{ENB}_k(\mathcal{D}_{n, r}) - \text{NB}_k(\boldsymbol{\theta}_r) \rVert)$ for other $n$
\EndFor
\EndFor
\State Find $n_1$, the smallest $n$ such that Algorithm \ref{alg.int} with $\{\{\text{ENB}_k(\mathcal{D}_{n, r})\}_{k=1}^K\}_{r=1}^R$ based on the linear \linebreak \hspace*{12pt} approximations in Line 7 yields optimality assurance or relative EVSI $\ge \Gamma$
\State Extract $\{\{\text{ENB}_k(\mathcal{D}_{n_1, r})\}_{k=1}^K\}_{r=1}^R$ from Algorithm \ref{alg.int}
\For{$d$ in $1$:$R$}
\For{$k$ in $1$:$K$}
\State Let $l_{n_0, d, k}$ and $l_{n_1, d, k}$ be the $d^{\text{th}}$ order statistics of $\{\log(\lVert \text{ENB}_k(\mathcal{D}_{n_0, r}) - \text{NB}_k(\boldsymbol{\theta}_r) \rVert) \}_{r=1}^R$ and \linebreak \hspace*{42pt} $\{\log(\lVert \text{ENB}_k(\mathcal{D}_{n_1, r}) - \text{NB}_k(\boldsymbol{\theta}_r) \rVert) \}_{r=1}^R$ 
\State Let $r$ be the index of the sample $\mathcal{D}_{n_1, r}$ corresponding to $l_{n_1, d, k}$
\State Now use the linear function of $\log(n)$ passing through $(\log(n_0), l_{n_0, d, k})$ and $(\log(n_1), l_{n_1, d, k})$ to \linebreak \hspace*{42pt} get  $\log(\lVert \text{ENB}_k(\mathcal{D}_{n, r}) - \text{NB}_k(\boldsymbol{\theta}_r) \rVert)$ for other $n$
\EndFor
\EndFor
\State Find $n_2$, the smallest $n$ such that Algorithm \ref{alg.int} with $\{\{\text{ENB}_k(\mathcal{D}_{n, r})\}_{k=1}^K\}_{r=1}^R$ based on the linear \linebreak \hspace*{12pt} approximations in Line 16 yields optimality assurance or relative EVSI $\ge \Gamma$
 \State \Return $n_2$ as recommended $n$ 

\EndProcedure

\end{algorithmic}
\end{algorithm}

In Lines 2 and 3, we simulate $R$ parameter values from $p(\boldsymbol{\theta})$ and obtain the corresponding population-level NB values, optimal intervention $m_r$ for each repetition, and the expected population-level NB of the best intervention under $p(\boldsymbol{\theta})$. We use these quantities to consider all $n$ in Algorithm \ref{alg2}, so certain steps of Algorithm \ref{alg.int} do not need to be rerun for each implementation. In Line 4, we implement Algorithm \ref{alg.int} by simulating samples of size $n_0$ and extract the sampling distribution estimate for ENB. Since we estimate the joint sampling distribution of ENB, we can model the \emph{conditional} ENB values considered in Section \ref{sec:proxy}. 

Unlike for $\text{ENB}_k(\boldsymbol{u}_r)$ from the proxy sampling distribution in Theorem \ref{thm1}, there is no relationship between the $\text{ENB}_k(\mathcal{D}_{n,r})$ values corresponding to two different sample sizes that happen to have the same indices for $r$ and $k$. In Line 7 of Algorithm \ref{alg2}, we construct linear approximations to model the dispersion in the sampling distribution as a function of $\log(n)$ using the slope of -0.5 based on asymptotic theory in Theorem \ref{thm1}. For moderate $n$, these asymptotic slopes may not be accurate -- especially when $p(\boldsymbol{\theta})$ is informative and facilitates Bayesian analysis of $\mathcal{D}_n$. Thus, we only use those slopes to initialize our method. We note that we can uniquely recover $\text{ENB}_k(\mathcal{D}_{n,r})$ from  $\log(\lVert \text{ENB}_k(\mathcal{D}_{n, r}) - \text{NB}_k(\boldsymbol{\theta}_r) \rVert)$ if we retain the sign of $\text{ENB}_k(\mathcal{D}_{n_0, r}) - \text{NB}_k(\boldsymbol{\theta}_r)$.

We choose the next sample size $n_1$ at which to estimate ENB values in Line 10 of Algorithm \ref{alg2} as the smallest $n$ such that optimality assurance or relative EVSI is sufficiently large. This sample size could be found using binary search. We emphasize that a modified version of Algorithm \ref{alg.int} based on the linear approximations from Line 7 of Algorithm \ref{alg2} can be quickly implemented for new $n$ without simulating additional samples and computing their ENB values. Alternatively, both $n_0$ and $n_1$ could be user-specified inputs if one wants to assess design criteria for a range of sample sizes in $[n_0, n_1]$. Lines 5 to 10 can be ignored in that case. 

In Lines 12 to 18 of Algorithm \ref{alg2}, we construct linear approximations to model dispersion in the sampling distribution that are less reliant on asymptotic results. These approximations are obtained separately in Line 14 for each intervention $k$ by fitting a line through the same order statistic of the marginal sampling distribution at the sample sizes $n_0$ and $n_1$. Because Theorem \ref{thm1} ensures that the slopes of $\log\left(\left\lVert\text{ENB}_k(\boldsymbol{u}_r)~|~\{\text{ENB}_h(\boldsymbol{u}_r)\}_{h=1}^{k-1} -  \text{NB}_k(\boldsymbol{\theta}_r)\right\rVert\right)$ and $\log\left(\left\lVert\text{ENB}_k(\boldsymbol{u}_r) -  \text{NB}_k(\boldsymbol{\theta}_r)\right\rVert\right)$ from the proxy sampling distribution are the same, we use the \emph{marginal} sampling distributions to estimate slopes for \emph{conditional} sampling distribution dispersion on the logarithmic scale. To maintain the proper level of dependence in the joint sampling distribution of ENB, we group the lines from Line 16 across interventions based on the sample $\mathcal{D}_{n, r}$ that defines the linear approximations. 

We use this set of linear approximations to obtain the optimal sample size $n_2$ in Line 20. Because Algorithm \ref{alg2} allows us to model the sampling distribution of ENB throughout the $n$-space, the linear approximations in Lines 12 to 18 can also be used to assess how other quantities related to EVSI change with the sample size. Unlike optimality assurance and relative EVSI, those quantities may not be increasing functions of $n$. In that case, the recommended $n_2$ in Line 19 would coincide with the optimal $n$ found using a grid search that incorporates the linear approximations from Line 16. 

\section{Illustrative Examples}\label{sec:ex}

\subsection{Clinical Prediction Models}\label{sec:ex.cpm}

    We first showcase our method by considering SSD for the validation study of a clinical risk prediction model. The example we consider is described in \citet{sadatsafavi2026bayesian}, and it takes inspiration from the ISARIC 4C model for predicting deterioration in patients hospitalized due to COVID-19 infection \citep{gupta2021development}. For this example, the data consists of $n$ pairs of predicted risks and observed results: $\mathcal{D}_n = \{(\pi_i, y_i)\}_{i=1}^n$. We let $\phi$ denote the prevalence of COVID-19 deterioration (i.e., $\phi = \mathbb{E}(Y)$).  Moreover, $se = \Pr(\pi \ge z ~|~Y = 1)$ and $sp = \Pr(\pi < z~|~Y=0)$ are the sensitivity and specificity of the prediction model at a chosen threshold $z$. The parameters for this example are $\boldsymbol{\theta} = (\phi, se, sp)$. 

    Population-level NB is defined as follows for three competing interventions:
        \begin{equation}\label{eq:nb.cpm}
         {\textbf{NB}}(\boldsymbol{\theta}) = \begin{cases} 0 & \text{if $k = 0$ (treat no one)} \\[10pt]
   \phi se - \dfrac{z}{1-z}(1 - \phi)(1 - sp) & \text{if $k = 1$ (use model to decide)} \\[10pt]
   \phi - \dfrac{z}{1-z}(1 - \phi) & \text{if $k = 2$ (treat all)}.
   \end{cases}
    \end{equation}
    As in \citet{sadatsafavi2026bayesian}, we compute ENB
    by estimating all components of $\boldsymbol{\theta}$ using (frequentist) sample averages and substituting this estimate for $\boldsymbol{\theta}$ into (\ref{eq:nb.cpm}). We can bypass generating $\mathcal{D}_n$ and simulate these averages directly as described in Appendix B. The result in (\ref{eq:samp}) holds true for this example due to the central limit theorem. We note that $\text{ENB}_1(\mathcal{D}_n)$ and $\text{ENB}_2(\mathcal{D}_n)$ are not independent because both $\text{NB}_1(\boldsymbol{\theta})$ and $\text{NB}_2(\boldsymbol{\theta})$ in (\ref{eq:nb.cpm}) depend on the $\phi$ parameter.
    
\begin{figure}[!tb]
    \centering
    \includegraphics[width=\linewidth]{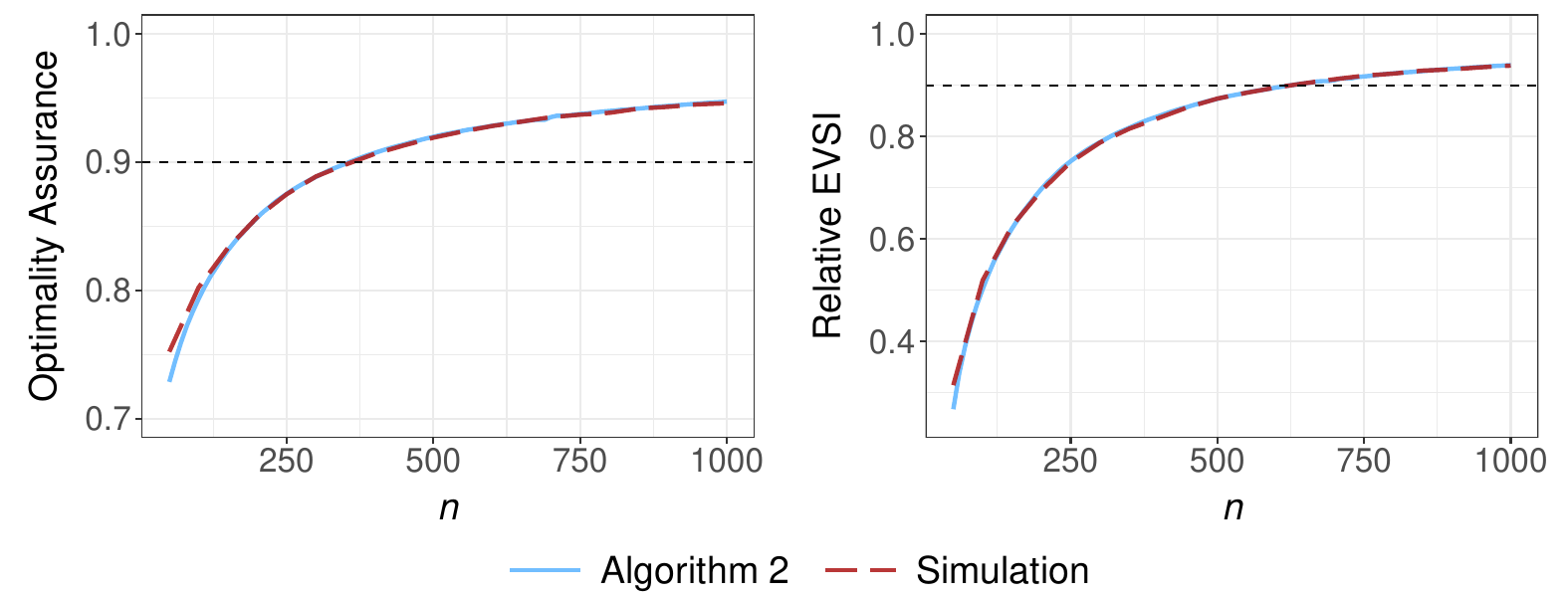}
    \caption{Plot of SSD criteria as a function of $n$ obtained using Algorithm \ref{alg2} and naive simulation for the clinical prediction model example. The horizontal dashed line represents $\Gamma = 0.9$.}
    \label{fig:cpm}
\end{figure}

    We construct the prior $p(\boldsymbol{\theta})$ by independently assigning a $\text{BETA}(116, 115)$ prior to $\phi$, a $\text{BETA}(3628, 1139)$ prior to the $c$-statistic of the prediction model, a $\mathcal{N}(-0.009, 0.125^2)$ prior to the model's calibration mean, and a $\mathcal{N}(0.995, 0.024^2)$ prior to the model's calibration slope. This prior induces a prior on $se$ and $sp$ as described in \citet{sadatsafavi2026bayesian}. We use a prediction threshold of $z = 0.2$. For illustration, we consider a target value of $\Gamma = 0.9$ for both optimality assurance and relative EVSI. We first implemented Algorithm \ref{alg2} with $n_0 = 150$ and $n_1 = 700$, spanning a range of sample sizes similar to that considered in \citet{sadatsafavi2026bayesian}.      The sample size recommendations obtained via Algorithm \ref{alg2} were $n = 357$ based on optimality assurance and $n = 627$ based on relative EVSI. We then approximated optimality assurance and relative EVSI by naively simulating the sampling distribution of ENB using Algorithm \ref{alg.int}  for $n \in \{50, 100, \dots, 1000\}$. All sampling distributions in this paper were estimated with $R = 10^5$ simulation repetitions. The maximum width of the 95\% Monte Carlo confidence interval for optimality assurance or relative EVSI based on naive simulation at any sample size is thus at most 0.0095. Figure \ref{fig:cpm} visualizes the SSD criteria estimated using both approaches as a function of the sample size. 

     For this example, the results from our linear approximations in Algorithm \ref{alg2} align well with those obtained using naive simulation. Nevertheless, we observe slight deterioration in the performance of Algorithm \ref{alg2} for smaller $n \in [50, 100]$; the performance could be improved for smaller $n$ by anchoring the linear approximations at sample sizes near the range of $n$ values we would like to explore. After obtaining all $(\phi_r, se_r, sp_r)$ values from $p(\boldsymbol{\theta})$, only 5 seconds were required on a standard laptop to approximate each blue curve via Algorithm \ref{alg2} in Figure \ref{fig:cpm}. Roughly 20 seconds were required to estimate each red curve using naive simulation. While this initial example is not very computationally intensive, Algorithm \ref{alg2} is more efficient because we need only estimate the sampling distribution of ENB at two values of $n$.

\subsection{Markov Decision Models}\label{sec:ex.markov}

Our second illustrative example involves a health economics study that aims to reduce uncertainty about the parameters of a Markov decision model inspired by \citet{jalal2018gaussian}. This Markov model simulates a cohort of 30-year-old patients with a genetic disorder. The model has three states: well, disabled, and dead. Three interventions are available to prevent this disorder from causing permanent disability, including a standard of care $(k = 0)$. This disability reduces patient quality of life. As in \citet{jalal2018gaussian}, we assume patients experience an annual mortality rate that increases by 0.5\% per year in the well state and by 1\% per year in the disabled state.

The full model includes 17 parameters; however, only the four parameters that are uncertain comprise $\boldsymbol{\theta}$. For $k = 1, 2$, the parameter $\mu_k$ denotes the average number of annual hospital visits required while receiving intervention $k$. The parameter $\pi_k$ represents the annual probability of failing intervention $k = 1, 2$. Thus, $\boldsymbol{\theta} = (\mu_1, \mu_2, \pi_1, \pi_2)$. For this example, the population-level $\text{NB}_0(\boldsymbol{\theta})$ per patient is assumed to be known exactly because no parameters with uncertainty pertain to the standard of care. In Appendix c, we describe how $\text{NB}_1(\boldsymbol{\theta})$ is a function of $\mu_1$ and $\pi_1$ that accounts for costs of the intervention, hospital costs, and quality of life over the remaining expected lifetime of a 30-year-old patient. It follows that $\text{NB}_2(\boldsymbol{\theta})$ is similarly a function of $\mu_2$ and $\pi_2$.  

For this study, we will observe two groups of $n$ 30-year-old patients for a 1-year period, where one group receives intervention 1 and the other receives intervention 2. We let $Y_{k, i}$ denote whether patient $i$ receiving intervention $k$ fails their intervention within a year; the number of hospital visits for this patient is $V_{k,i}$. The data $\mathcal{D}_n$ thus consist of $\{y_{1,i}, v_{1,i}\}_{i=1}^n$ and $\{y_{2,i}, v_{2,i}\}_{i=1}^n$. We construct the prior $p(\boldsymbol{\theta})$ by independently assigning a $\text{GAMMA}(10, 10)$ prior to $\mu_1$, a $\text{GAMMA}(20, 10)$ prior to $\mu_2$, a $\text{BETA}(2,8)$ prior to $\pi_1$, and a $\text{BETA}(3,7)$ prior to $\pi_2$. As described in Appendix B, $\text{ENB}_k(\mathcal{D}_n)$ is computed as the mean output of the Markov model over the joint posterior of $\mu_k~|~\{v_{k,i}\}_{i=1}^n$ and $\pi_k~|~\{y_{k,i}\}_{i=1}^n$. Readers may also refer to \citet{jalal2018gaussian} for further explanation of the model and priors.  

The result in (\ref{eq:samp}) holds true for this example with posterior means because the Markov model is a smooth function of $\boldsymbol{\theta}$ and the regularity conditions for the Bernstein-von Mises Theorem are satisfied \citep{vaart1998bvm}. For illustration, we consider a target value of $\Gamma = 0.85$ for optimality assurance. Instead of using relative EVSI, we consider SSD based on optimizing ENBS for this example. We calculate ENBS by multiplying the (per-patient) EVSI from (\ref{eq:evsi}) by the size of the patient population before subtracting the planned cost of conducting the study. For illustration, we suppose a population size of 500 patients, a fixed study cost of $\$100000$, and a variable study cost of $\$2000$ per patient. 

\begin{figure}[!tb]
    \centering
    \includegraphics[width=\linewidth]{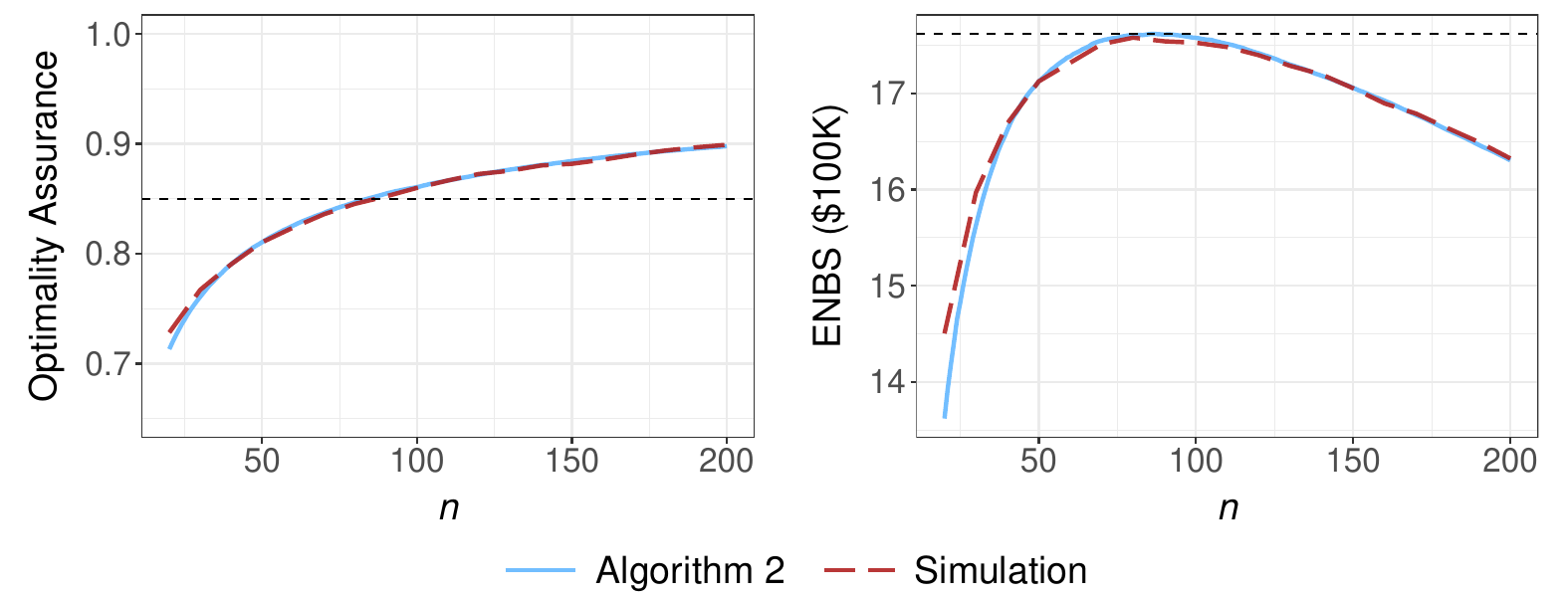}
    \caption{Plot of SSD criteria as a function of $n$ obtained using Algorithm \ref{alg2} and naive simulation for the Markov decision model example. The horizontal dashed line represents $\Gamma = 0.85$ for optimality assurance and the maximum ENBS (measured in $100000$) otherwise.}
    \label{fig:markov}
\end{figure}



We implemented Algorithm \ref{alg2} with $n_0 = 40$ and $n_1 = 150$ to explore the performance our method with smaller sample sizes.  The sample size recommendations obtained via Algorithm \ref{alg2} were $n = 84$ based on optimality assurance and $n = 86$ based on maximizing ENBS. We then naively simulated the sampling distribution of ENB using Algorithm \ref{alg.int}  for $n \in \{20, 30, \dots, 200\}$. Figure \ref{fig:markov} visualizes the SSD criteria estimated using both approaches. The results from Algorithm \ref{alg2} again align well with those obtained using naive simulation, with slight deterioration for smaller sample sizes. Since ENBS is not a monotonic function of $n$, it is difficult for naive simulation at the coarse grid of $n \in \{20, 30, \dots, 200\}$ to precisely reflect that the maximum occurs in a neighbourhood of $n = 86$. For this more computationally intensive example, 40 minutes on a high-performance computing server with 72 cores were required to approximate each blue curve in Figure \ref{fig:markov}. Roughly 6.5 hours were required to estimate each red curve using naive simulation.

\subsection{Data-Driven Net Benefit}\label{sec:ex.dd}

Our final example considers SSD for a health economics study that compares two clinical interventions to treat dyspepsia. This example is inspired by a study described in \citet{willan2004incremental}. In this study, intervention $k = 1$ is omeprazole, and intervention $k = 2$ is omeprazole in conjunction with metronidazole and clarithromycin. Intervention $k$ has an average effectiveness $E_k$ and average cost $C_k$; these population-level parameters comprise $\boldsymbol{\theta}$. Given a willingness to pay of \$1000 per unit of  effectiveness, the population-level NB  for intervention $k$ over a one-year period is defined as
\begin{equation*}
\text{NB}_k(\boldsymbol{\theta}) = 1000 \times E_k - C_k.
\end{equation*}
We also define $\text{NB}_0(\boldsymbol{\theta}) = 0$ as the population-level NB of not administering any intervention. 

We plan to collect data $\mathcal{D}_n$ from $n = n_1 + n_2$ patients that are randomly allocated to intervention 1 or 2 in equal proportion. The bivariate data from patient $i = 1, \dots, n_k$ allocated into intervention $k$ are $(e_{ki}, c_{ki})$. For this example, $e_{ki} \in \{0,1\}$ denotes whether participant $i$ did \emph{not} experience severe dyspeptic symptoms in the year after starting intervention $k$, and $c_{ki}$ denotes the cost associated with their treatment and symptoms over the year. In Appendix D, we describe the data-generation process considered and how we induce negative dependence between patient-level costs and effectiveness.   For illustration, we consider a target value of $\Gamma = 0.8$ for SSD for optimality assurance and relative EVSI.

To roughly align with summary statistics from \citet{willan2004incremental}, we construct a prior distribution $p(\boldsymbol{\theta})$ by independently assigning a $\text{BETA}(7.4, 12.6)$ prior to $E_1$, a $\text{BETA}(10.2, 9.8)$ prior to $E_2$, a $\text{GAMMA}(2618, 5)$ prior to $C_1$, and a $\text{GAMMA}(2310, 5)$ prior to $C_2$. We introduce priors on additional parameters required for data generation in Appendix C. Because \citet{willan2004incremental} computed ENB based on the data using a model-free approach, we use a nonparametric approach based on the Bayesian bootstrap \citep{rubin1981bayesian} to obtain $\text{ENB}_1(\mathcal{D}_n)$ and $\text{ENB}_2(\mathcal{D}_n)$. Full details regarding our Bayesian bootstrap procedure are also provided in Appendix C. We note that the result in (\ref{eq:samp}) is satisfied when using the Bayesian bootstrap to conduct inference for a function of averages \citep{lo1987large}.

\begin{figure}[!tb]
    \centering
    \includegraphics[width=\linewidth]{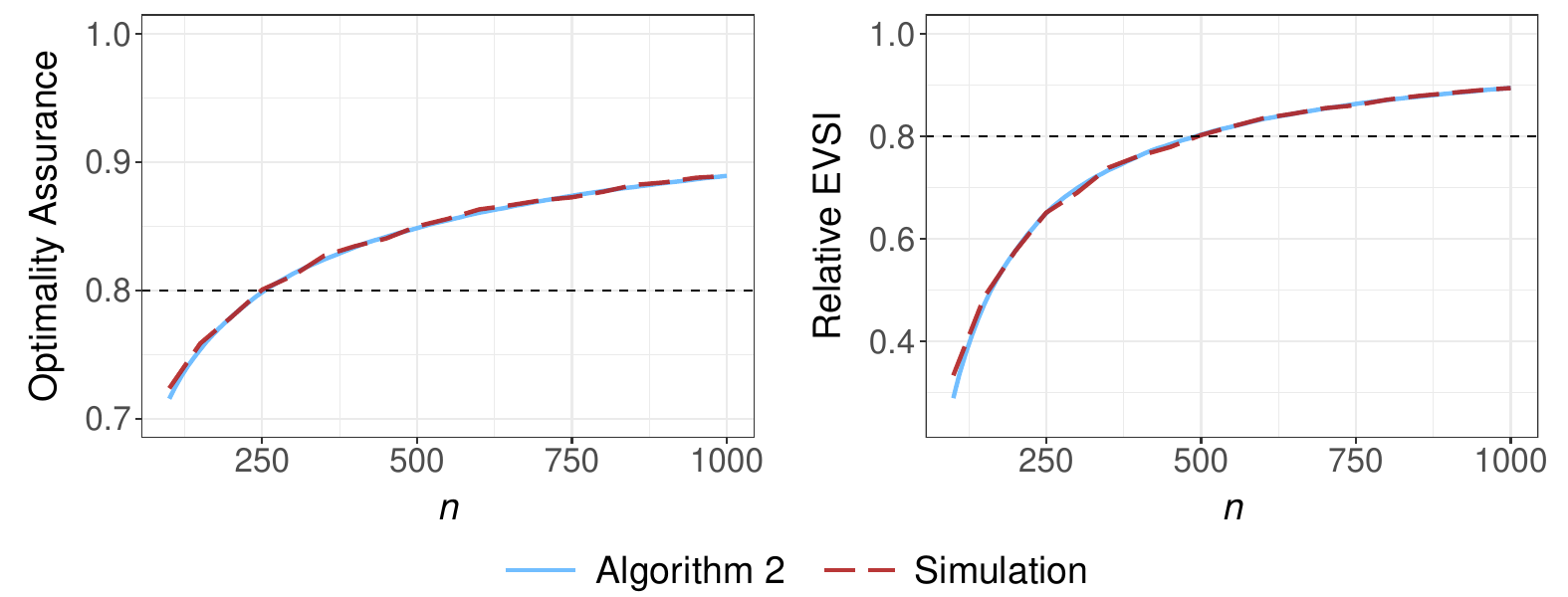}
    \caption{Plot of SSD criteria as a function of $n$ obtained using Algorithm \ref{alg2} and naive simulation for the data-driven NB example. The horizontal dashed line represents $\Gamma = 0.8$.}
    \label{fig:ddnb1}
\end{figure}


We implemented Algorithm \ref{alg2} with $n_0 = 200$ and $n_1 = 900$ to explore a range of sample sizes less than 1000.  The sample size recommendations obtained via Algorithm \ref{alg2} were $n = 255$ based on optimality assurance and $n = 491$ based on relative EVSI. We naively simulated the sampling distribution of ENB using Algorithm \ref{alg.int}  for $n \in \{100, 150, \dots, 1000\}$. As visualized in Figure \ref{fig:ddnb1}, the results from Algorithm \ref{alg2} align well with those obtained using naive simulation, with slight deterioration for smaller $n$. For this example, 30 minutes on a high-performance computing server with 72 cores were required to approximate each blue curve in Figure \ref{fig:ddnb1}. Roughly 5 hours were required to estimate each red curve using naive simulation.

\section{Discussion}\label{sec:disc}

In this paper, we developed an efficient framework to conduct sample size determination for studies with net benefit. This framework recommends optimal sample sizes that satisfy design criteria based on NB, including optimality assurance and criteria related to EVSI. The computational efficiency of this framework relies on the large-sample normal approximation in (\ref{eq:samp}) and a resulting proxy for the joint sampling distribution of ENB to motivate estimating the true sampling distributions at only two sample sizes. This approach substantially decreases the computational burden of designing studies with NB, improving their accessibility for decision makers that want to choose between competing interventions using ENB.

The methods proposed in this paper could be extended in several aspects. In this work, we assumed that it is computationally feasible to directly compute ${\textbf{ENB}}(\mathcal{D}_{n})$ for a very large number of simulation repetitions at a given sample size $n$. As discussed in Section \ref{sec:intro}, various strategies \citep{strong2014estimating, jalal2018gaussian, li2024accurate, menzies2016efficient} have been developed to approximate the relationship between $\mathcal{D}_{n}$ and ${\textbf{ENB}}(\mathcal{D}_{n})$ when it is not feasible to directly obtain ${\textbf{ENB}}(\mathcal{D}_{n})$ many times. Our efficient approach to explore the $n$-space in Algorithm \ref{alg2} may be combined with modified versions of Algorithm \ref{alg.int} that use approximation methods to obtain the sampling distribution estimate $\{\{\text{ENB}_k(\mathcal{D}_{n, r})\}_{k=1}^K\}_{r=1}^R$. Before combining our approach with other methods, one should conduct a small-scale simulation to verify the quality of the required normal approximation in (\ref{eq:samp}). Departures from the result in (\ref{eq:samp}) that stem from the approximation method used may introduce additional error when computing quantities based on NB throughout the $n$-space via Algorithm \ref{alg2}. To explore the finite-$n$ error associated with exploiting the asymptotic results in Section \ref{sec:proxy}, we only considered the performance of Algorithm \ref{alg2} for examples where it was feasible to repeatedly compute ${\textbf{ENB}}(\mathcal{D}_{n})$ directly. 

Finally, we focused on settings where the sample $\mathcal{D}_n$ provides information about all parameters in $\boldsymbol{\theta}$. Nevertheless, only partial information about certain components of $\boldsymbol{\theta}$ may be available in various studies with NB. The EVSI is often compared to the expected value of \emph{partial} perfect information (EVPPI) in those studies \citep{sadatsafavi2013need, heath2016estimating}, where uncertainty in the components of $\boldsymbol{\theta}$ that are not informed by $\mathcal{D}_n$ is incorporated. Calculating EVPPI requires additional Monte Carlo simulations that are even more intensive than those considered in this paper. Future work could extend the theory and algorithms in this paper to accommodate these settings with partial information.

 \section*{Supplementary Material}
These materials include the proof of Theorem \ref{thm1}, as well as additional context for the examples in Section \ref{sec:ex}. The code to implement our methods and conduct our numerical studies is available online: \url{https://github.com/lmhagar/SSD-NB}.


	\section*{Funding}
 
LH acknowledges the support of a postdoctoral fellowship from the Natural Sciences and Engineering Research Council of Canada (NSERC). MS and TT are supported by a CIHR Team Grant No. (PHT 178432). PG acknowledges support from NSERC Discovery Grant RGPIN-2025-04355.
	

\bibliographystyle{chicago}


\end{document}